\documentclass[acmtog,nonacm]{acmart}
\AtBeginDocument{%
  }

\setcopyright{none}
\acmISBN{978-1-4503-XXXX-X/2018/06}

\usepackage[ruled,vlined]{algorithm2e}
\newtheorem{remark}{Remark}
\usepackage{enumitem}
\usepackage{comment}

\begin{document}
% \raggedbottom
\title{Adaptive Worlds for Walk on Spheres: See Only What Matters by On-demand Level of Details}

\author{Yunfeng Liao}
\authornote{Both authors contributed equally to this research.}
\author{Zihao Lin}
\authornotemark[1]

\author{Xiucheng Li}
\affiliation{\institution{Harbin Institute of Technology (Shenzhen)}\city{Shenzhen}\state{Guangdong}\country{China}}

% \affiliation{%

% \affiliation{%

% \affiliation{%

% \affiliation{%

% \affiliation{%

% \affiliation{%

% \affiliation{%


\begin{abstract}
For elliptic PDEs, distant or occluded structures can influence a queried solution through global propagation, making geometric visibility insufficient for level-of-detail (LoD) selection. We introduce a query-dependent LoD framework for grid-free Monte Carlo PDE solvers that minimizes evaluation cost under a prescribed representation-error budget. Our criterion combines the probability that stochastic propagation reaches a scene component with the PDE response error introduced by its simplification. To estimate influence across different equations and boundary conditions, we introduce discrete influence propagation (DIP), a lightweight grid-based process accelerated by spatial state elimination and spectral precomputation. DIP supports efficient local geometric edits by updating only affected transitions and exploits query coherence through signed-difference propagation and historical reuse. Deterministic influence intervals further enable decision-based early stopping. The framework complements Walk on Spheres and its acceleration methods by extending on-demand solution evaluation to query-dependent scene representation.
\end{abstract}



\keywords{}
%   \includegraphics[width=\textwidth]{wosskeleton_low.png}


\maketitle
\thispagestyle{fancy}\fancyfoot[C]
{\footnotesize Preprint}

\section{Introduction}

Level of detail (LoD) has been a fundamental technique in computer graphics for managing the complexity of large-scale scenes~\cite{Hoppe1997ViewDependentRefinement}. By replacing distant or less important objects with cheaper representations, conventional LoD systems allow rendering and simulation algorithms to allocate computation where it matters most. Rendering-oriented LoD typically determines representation fidelity through geometric distance, projected size, visibility, and camera motion~\cite{Luebke2003LevelOfDetail}.

Recent advances in grid-free Monte Carlo solvers have brought a similar notion of adaptivity to partial differential equations (PDEs). In particular, Walk on Spheres (WoS) provides an efficient way to solve elliptic PDEs on complex domains without constructing a global discretization~\cite{Sawhney2020MonteCarloGeometryProcessing,Sawhney2022GridFree}. Through stochastic trajectories, WoS evaluates the solution only at queried locations, making it particularly attractive for sparse queries in complex environments. Recent works have further explored caching and reuse strategies to improve efficiency across multiple evaluations~\cite{Miller2023BoundaryValueCaching,Bakbouk2023MeanValueCaching,Zhou2025HarmonicCaching}. However, while WoS adapts where computation is performed, scene fidelity is still typically specified independently of the current query.

This assumption becomes increasingly inefficient for large and complex environments. A single PDE query may involve numerous geometric objects and boundary conditions, yet their contributions to the queried solution can differ by orders of magnitude. Moreover, unlike straight rays, Brownian trajectories can travel around obstacles and reach visually occluded components, making geometric visibility insufficient for assessing their importance. This raises a fundamental question: \emph{Can a solver adapt not only its computation, but also the fidelity of the world it sees according to the current query?}

We answer this question by introducing a query-dependent LoD framework for grid-free solvers. The central idea is to replace geometry-driven importance with \emph{PDE influence}, which measures how much a scene component can affect the solution at the current query. For a component $\mathcal{O}_i$ and representation level $l$, we estimate its simplification-induced error at $q$ as $\varepsilon_i^{(l)}(q)\approx p_i(q)V_i^{(l)},$ where $p_i(q)$ denotes the probability that stochastic propagation from query point $q$ reaches $\mathcal{O}_i$, and $V_i^{(l)}$ measures the PDE response error introduced by using the level-$l$ representation. Given a representation hierarchy, this criterion allows us to minimize the estimated evaluation cost of the scene under a prescribed influence-weighted error budget.

The central challenge is to estimate $p_i(q)$ without incurring a cost comparable to that of solving the original PDE that it satisfies. Exploiting the duality between backward harmonic evaluation and forward diffusion, we introduce discrete influence propagation (DIP), a lightweight grid-based process that estimates the influence of all components simultaneously through a single mass injection. Its transition-operator formulation accommodates different equations and boundary conditions and permits local geometric edits by updating the affected transitions.

We accelerate DIP by eliminating intermediate states within spatially coherent regions and analytically summing slowly decaying spectral modes. For moving queries, signed-difference propagation exploits cancellation between successive injections, while previously evaluated states serve as additional absorption sites. Furthermore, the discrete nature of LoD selection allows propagation to terminate as soon as the unresolved mass can no longer alter the selected representation. Together, these techniques extend the on-demand nature of WoS from solution evaluation to scene representation. Our contributions are summarized as follows:
\begin{itemize}[nosep]
    \item A query-dependent LoD framework for grid-free Monte Carlo PDE solvers based on discrete influence propagation, supporting different equations, mixed boundary conditions, and local geometry updates.
    \item Spatial, spectral, and incremental acceleration of influence propagation with decision-based early stopping.
\end{itemize}

\section{Related Work}
\paragraph{Level of Detail and Adaptive Representation.} Level-of-detail (LoD) techniques manage scene complexity by constructing multiresolution representations and selecting detail according to task requirements~\cite{Luebke2003LevelOfDetail}. Progressive meshes support selective geometric refinement and view-dependent resolution selection~\cite{Hoppe1996ProgressiveMeshes,Hoppe1997ViewDependentRefinement}. Recent methods extend these principles to implicit surfaces through octree-based feature hierarchies~\cite{Takikawa2021NeuralLOD} and to Gaussian representations through hierarchical aggregation with smooth transitions~\cite{Kerbl2024HierarchicalGaussians} and camera-distance-based selection~\cite{Kulhanek2025LODGE}. These rendering-oriented methods preserve geometric or visual fidelity while reducing computational and memory costs. Our framework instead selects detail according to stochastic PDE influence and simplification-induced response error at the current query.

% \paragraph{PDE-Aware Modeling and Shape Optimization.} Goal-oriented estimators control simplification-induced PDE errors~\cite{Li2013GoalOrientedSimplification,Li2013EngineeringAnalysisError}, while analysis-aware defeaturing estimates energy errors and adaptively restores relevant features~\cite{Buffa2022Defeaturing,Antolin2024Defeaturing}.
% Shape optimization uses domain derivatives to improve physical objectives~\cite{Henrot2018ShapeVariation,Allaire2004ShapeOptimization}, with differentiable Monte Carlo solvers enabling mesh-free geometry sensitivities for inverse design and shape recovery~\cite{Yu2024DifferentialMonteCarlo,Miller2024DifferentialWoS}.
% These works optimize physical domains or control modeling errors for prescribed analyses. Our focus is selecting among scene representation levels at runtime as queries change, using stochastic propagation influence to weight simplification-induced response errors.

\paragraph{Grid-Free Monte Carlo PDE Solvers.} Grid-free Monte Carlo methods evaluate PDE solutions pointwise without volumetric meshing~\cite{Sawhney2020MonteCarloGeometryProcessing}. WoS exploits the mean value property of harmonic functions to replace Brownian trajectories with successive sphere exits. Subsequent extensions accommodate spatially varying coefficients~\cite{Sawhney2022GridFree}, Neumann and Robin boundary conditions~\cite{Sawhney2023WalkOnStars,Miller2024WalkinRobin}, and surface PDEs~\cite{Sugimoto2024ProjectedWoS}. While these methods adapt computational effort to individual queries, the geometric representation used throughout the walks is typically fixed. Our framework extends this adaptivity to the scene itself.

\paragraph{Caching and Propagation Acceleration.} Spatial coherence between PDE queries has motivated various strategies for reusing computation. Acceleration methods reuse boundary and volumetric estimates~\cite{Miller2023BoundaryValueCaching,Bakbouk2023MeanValueCaching}, local harmonic expansions~\cite{Zhou2025HarmonicCaching}, and paths through fixed spherical probes~\cite{Huang2026WalkOnProbes}. Walk on Decomposed Subdomains couples Monte Carlo local first-passage operators through a sparse deterministic solve~\cite{Jambon2026WoDS}. Similar to the latter, DIP exploits the locality of transition operators to accommodate geometric edits. Our discrete propagation, however, estimates component influence for representation selection, leaving the final PDE evaluation to the underlying grid-free solver.
% \section{Influence-Driven Scene Adaptation}
% \label{sec:selection}
% The influence-weighted criterion separates the response error of a representation from the probability that this error affects the current query. Whereas the response-error scale $V_i^{(l)}$ is associated with the representation hierarchy, the influence $p_i(q)$ changes as the query moves. We therefore maintain a lightweight auxiliary propagation model for estimating influence and update it incrementally between queries. This model guides representation selection; the selected scene is subsequently evaluated by the grid-free PDE solver. Its spatial discretization is used only for scheduling and does not provide the final PDE solution.

\section{Method}
\label{sec:method}

Though Monte Carlo PDE solvers excel in sparse querying, their cost still heavily depends on geometry queries used for each query. A scene representation accurate at a certain query may become unnecessarily expensive for the solver at another. As levels of details prevails in rendering, we propose an online influence-driven scene adaptation framework which selects a query-dependent scene representation to balance the saved overheads and the representation error introduced by representation simplification. 

For a scene component $\mathcal O_i$, let $\{\mathcal O_i^{(l)}\}$ denote its representation hierarchy, where $l=0$ is the reference representation and larger $l$ denotes progressively coarser representations. Each level is characterized by two quantities. The response-error scale $V_i^{(l)}$ measures the error introduced when the component is represented at level $l$, which is devised independent of queries for simplification. It is obtained during an offline calibration of the representation hierarchy, for example from the discrepancy between the responses of the simplified and reference components on an enclosing interface. The evaluation cost $C_i^{(l)}(q)$ approximately reflects the expected online overhead of a walk starting at $q$, associated with that level, involving representation access, distance evaluation and intersection queries. 

For PDEs governed by first-hit distribution like second-order elliptic equations, with $p_i(q)$ the probability that a propagation starting at $q$ first reaches the boundary of $\mathcal O_i$, it is natural to associate the downgrade error of $\mathcal{O}_i$ to $q$ with $p_i(q)V_i^{(l)}$.  Given a representation-error budget $\varepsilon_{\mathrm{rep}}$, the ideal query-dependent selection $ \mathbf l=(l_1,\ldots,l_K) \in \mathbb{Z}^K$ of $K$ objects minimizes the cost of the selected scene within the budget (Eq.~\ref{eq:lod-cost-selection}). The final PDE solution is then still evaluated by grid-free solvers on the selected scene.
\begin{equation}
\min_{\mathbf l} \sum_i C_i^{(l_i)}(q) \quad \text{s.t.}\quad \sum_i p_i(q)V_i^{(l_i)} \leq \varepsilon_{\mathrm{rep}}.
\label{eq:lod-cost-selection}
\end{equation}

This optimization is a canonical backpack problem but become expensive with numerous components. Thus in practice, we refine any level that violates its component allowance, then greedily coarsen the remaining components in descending order of cost saving per added influence-weighted error, accepting each change only if the global error budget remains satisfied. Also, $C_i^{(l_i)},V_i^{(l_i)}$ can be precomputed if assumed independent of $q$. 

However, the exact influence is not available before propagation and the selection problem is discrete. Unlike rays that travel along straight lines, diffusion paths can reach a component through arbitrarily complex trajectories, making the first-hit probability \(p_i(q)\) difficult to estimate directly from geometric visibility. Whence the challenge falls on an efficient and robust influence estimator $\hat{p}_i(q)$. We then introduce a lightweight grid-based discrete influence propagation (DIP), represented by a nonnegative transition operator and applicable to PDEs whose auxiliary propagation admits a transition-probability formulation. DIP supports incremental updates when the query moves and local operator updates when only a small part of the geometry changes.  We then develop separate spatial and spectral strategies for reducing propagation cost, followed by deterministic influence bounds that enable decision-based early stopping.

\subsection{Discrete Influence Propagation}
\label{sec:influence-estimation}

Take Laplace problems for example, the influence quantity has a direct first-passage interpretation. Let $\Gamma_i\subset\partial\Omega$ be the absorbing boundary associated with component $\mathcal O_i$, and $\tau$ the first exit time of Brownian motion $X_t$ from $\Omega$.The probability that propagation from $q$ reaches $\Gamma_i$ is $p_i(q)=\mathbb P_q\{X_\tau\in\Gamma_i\}$ satisfying $\Delta p_i=0\ \text{in }\Omega, p_i|_{\Gamma_i}=1,p_i|_{\partial\Omega\setminus\Gamma_i}=0.$  Solving this boundary-value problem separately for every $\mathcal O_i$ would duplicate the computation performed by the final PDE solver. Instead, we turn to the backward--forward duality: a single unit mass is injected at $q$ and its absorption on all component boundaries is accumulated simultaneously. 

More precisely, let $\rho(t,x;q)$ solve $\partial_t\rho=\Delta\rho$ with $\rho(0,x;q)=\delta(x-q)$ and zero density on the absorbing boundaries.  With the outward normal $n$, the accumulated outward flux through $\Gamma_i$ is 
$a_i(t;q)= -\int_0^t\int_{\Gamma_i} \nabla_x\rho(s,x;q)\cdot n(x)\,dS(x)\,ds$. Green's identity gives 
\begin{equation}
p_i(q)=
a_i(t;q)+
\int_\Omega \rho(t,x;q)p_i(x)\,dx .
\label{eq:influence-forward-backward}
\end{equation}
Thus, the absorbed mass is a monotone estimate of the influence, while the mass remaining in the domain accounts for the unresolved contribution. 

DIP discretizes this propagation as a nonnegative mass-transfer process on a background grid. Let matrices $Q$ and $R$ map transient states to transient states and transient states to component accumulators, respectively. With row-vector convention, $Q\geq0,R\geq0,Q\mathbf 1+R\mathbf 1\leq\mathbf 1.$ For a spatial query $q$, the interpolated injection vector $b(q)$ distributes unit mass over the propagation states, with $b(q)\geq0$ and $b(q)\mathbf 1=1$.   The forward update is 
\begin{equation}
m^{(0)}=b(q),
a^{(0)}=0,
m^{(k+1)}=m^{(k)}Q,
a^{(k+1)}=a^{(k)}+m^{(k)}R .
\label{eq:influence-discrete-propagation}
\end{equation}
where $m^{(k)}, a_i^{(k)}$ are the unresolved mass and the mass already assigned to component $i$.  Under eventual termination, the discrete influence is $\widehat p(q) = b(q)\sum_{k=0}^{\infty}Q^kR = b(q)(I-Q)^{-1}R .$ The inverse characterizes the complete propagation but is not formed
explicitly since it is generally dense and costly to update after local modifications Indeed, DIP evaluates the same operator through the forward updates. 

For the Laplace problem, $Q$ and $R$ discretize the first-passage process described above. More generally, the same construction applies to PDEs whose auxiliary propagation can be represented by nonnegative transition probabilities where $\widehat p_i(q)$ retains the interpretation of the propagation weight assigned to component $i$ even when not Brownian.

\subsubsection{Extension to Other Transition-based PDEs}
For non-isotropic diffusion \(\nabla\!\cdot(\alpha(x)\nabla u)=0\), the face-centered coefficient \(\alpha_{xy}\) determines the relative transfer between neighboring auxiliary states where $Q_{xy}=\alpha_{xy} / \sum_{z \sim x}^{}\alpha_{xz}, \alpha_{xy}=\alpha((x+y) /2)$ for $y$ adjacent to $x$. This can likewise extends to drifted cases. As for the screened Poisson \(\Delta u-\kappa^2u=0\), propagation additionally loses mass before reaching a boundary. With total outgoing rate $\lambda_x$ at $x$ and $s_x=\lambda_x$, the mass transfer becomes $\Delta m_{x\to y}^{(k)}=m_x^{(k)}s_x Q_{xy}$. 

\subsubsection{Extension to Non-absorbing Boundaries.} 
Boundary conditions determine how mass arriving at a component is accumulated or returned to the propagation states. At a Dirichlet contact, the arriving mass $w$ is fully assigned to the component accumulator $a_i$. For homogeneous Neumann boundaries, however, every reflected path is affected by the contacting geometry, even though no mass is absorbed. Accumulating every contact would instead overemphasize frequently revisited surfaces. We therefore adopt a heuristic Robin-type condition for auxiliary propagation, partially absorbing the arriving mass while allowing the remainder to continue:
\begin{equation}
a_i\leftarrow a_i+(1-\beta)w,
m_x^{(k+1)}\leftarrow m_x^{(k+1)}+\beta w,
\quad 0\leq \beta <1.
\label{eq:ca-neumann-contact}
\end{equation}
whose first-order normal expansion is $\rho+ \beta h(1-\beta)^{-1} \partial_n\rho =0$.This attenuation suppresses repeated local recirculation while preserving the influence of subsequent boundary encounters. Rather than a discretized approximation of physical first-hit probability, the resulting $\widehat p_i(q)=a_i$ merely serves as an auxiliary selection weight. 

%**Early Stop**. The remaining mass $r^{(k)}=\|m^{(k)}\|_1$ yields the conservative bounds $a_i^{(k)} \leq \widehat p_i(q) \leq \min\{1,a_i^{(k)}+r^{(k)}\}$, in which the lower bound records resolved mass, while the upper bound assigns all unresolved mass to component $i$. Propagation may thus terminate once the unresolved mass can no longer alter the LoD decision.

\subsection{Spatial and Spectral Acceleration}
\label{sec:dip-acceleration}
DIP can be accelerated by analytically summing propagation that is either trapped inside empty spatial regions or concentrated in slowly decaying spectral modes. They yield hierarchical first-exit transfers and spectral precomputation, respectively. Both preserve the discrete influence operator while reducing repeated online updates.

\subsubsection{Octree-Structured Spatial Acceleration}
\label{sec:spatial-acceleration}
DIP can skip repeated propagation through empty space by replacing the internal states of a hierarchical cell with its first-exit transfer. If $I$ denotes the cell interior and $B$ its first-exit states, the transfer operator of the underlying fine chain follows by standard elimination of transient Markov states: $K_{IB} = P_{IB}+P_{II}K_{IB} = (I-P_{II})^{-1}P_{IB}.$

Eliminating a large connected region produces a dense local system, requiring $O(n^2)$ storage and $O(n^3)$ direct factorization for $n$ internal states. We therefore partition the grid into bounded-size blocks using a quad-/oct-tree and eliminate each connected interior separately. The resulting dense transfers still increase the cost per propagation step. Reduced float precision, sparsification by discarding negligible mass equipped with non-negative low-rank approximations can further reduce storage and computation overheads when accuracy permits.

\subsubsection{Spectral Acceleration of Auxiliary Propagation}
\label{sec:auxiliary-spectral}

Point-source diffusion can exhibit a long tail dominated by slowly decaying modes of the transition matrix $Q$. One can remove them from the initial injection $b$, evaluate their accumulated contributions analytically, and propagate only the remaining signed mass.

Suppose $Q$ admits an eigen-decomposition $Q=V\Lambda V^{-1}$, let $\Phi$, $\Psi$ and $\Lambda_s$ be the selected right and left eigenvectors, and eigenvalues corresponding to slowly decaying eigenmodes indexed by $\mathcal J$, with $\Psi^\top\Phi=I$, then the projection of the point mass onward is $b_s=b\Phi\Psi^{\top}$ and the remaining mass becomes $r=b-b_s$. Then the occupation of slow modes $\nu_{\text{slow}}$ satisfies
% $$
% \begin{aligned}
% \nu_{\text{slow}} &= \sum_{k=0}^{\infty} \sum_{(\lambda,\phi,\psi) \in (\Lambda_s,\Phi,\Psi)}^{} (bQ^k\phi)\psi^{\top} = \sum_{k,(\lambda,\phi,\psi)}^{} b\lambda^k\phi\psi^{\top} \\
% &=b\Phi\left(\sum_{k}^{}\Lambda_s^k\right)\Psi^{\top} =b\Phi(I-\Lambda_s)^{-1}\Psi^{\top},
% \end{aligned}$$
$$
    \nu_{\text{slow}} = \sum_{k=0}^{\infty} \sum_{j \in \mathcal{J}}^{} (bQ^k\phi_j)\psi_j^{\top} =\sum_{k=0}^{\infty} \sum_{j \in \mathcal{J}}^{} b\lambda_j^k\phi_j\psi^{\top}_j=b\Phi(I-\Lambda_s)^{-1}\Psi^{\top},
$$
showing that propagating $r$ can recover the entire occupation $\nu$ by $$
\nu := b\sum_{k=0}^{\infty}Q^k = (b_s+r)\sum_{k=0}^{\infty}Q^k= \nu_\text{slow} +\sum_{k=0}^{\infty} rQ^k.
$$

With the precomputed bases $\Phi,\Psi$, we evaluate $\nu_\text{slow}$ first and propagate $r$ on the CA to obtain $\nu$. Furthermore, though $Q$ need not be symmetric, one can obtain both $\Phi$ and $\Psi$ from a single symmetric eigenproblem. Choosing positive weights satisfying $d_xQ_{xy}=d_yQ_{yx}$ makes $\mathsf S=D^{1/2}QD^{-1/2}$ symmetric where $D=\operatorname{diag}(d)$, whose orthonormal eigenvectors $U$ give $\Phi=D^{-1/2}U,\Psi=D^{1/2}U$.

The resulting basis can be shared across queries throughout the scene, amortizing the eigen-decomposition over repeated evaluations. Retaining $k_{\mathrm{sp}}$ modes over $n$ states requires $O(nk_{\mathrm{sp}})$ storage and reconstruction work, trading memory and preprocessing for a shorter propagation tail. After local geometry edits, the existing basis can also warm-start iterative eigensolvers to potentially accelerate basis updates.

\subsection{Incremental Propagation for Moving Queries}
\label{sec:incremental-updates}

For a continuously moving query, successive locations share much of their
propagation. Rather than injecting a unit mass at every new location, it is better to 
update the cached influence by propagating only the source difference
$\delta_b=b(q_{\mathrm{new}})-b(q_{\mathrm{old}})$. By linearity,
\begin{equation}
\widehat p(q_{\mathrm{new}})-\widehat p(q_{\mathrm{old}})
=\delta_b(I-Q)^{-1}R.
\label{eq:influence-source-difference}
\end{equation}

Since $\delta_b\mathbf 1=0$, two nearby point injections form a finite dipole whose opposite contributions cancel as diffusion proceeds. Unlike a single source, the dipole loses absolute mass even before encountering a boundary. Proposition~\ref{thm:dipole-cancellation} shows that once the diffusion length exceeds the query displacement, the unresolved mass decays as $O(\|h\|/\sqrt{Dt})$, whereas a single source preserves unit mass in free space.

\begin{proposition}% [Dipole decay]
\label{thm:dipole-cancellation}
Let $d$ solve $\partial_t d=D\Delta d$ in $\mathbb R^n$ with initial data $\delta_{q+h}-\delta_q$. For $t>0$, $\|d(t,\cdot)\|_{L^1} =2\operatorname{erf}\!\left(\frac{\|h\|}{4\sqrt{Dt}}\right) \leq\min\left\{2,\frac{\|h\|}{\sqrt{\pi Dt}}\right\}.$
\end{proposition}

For DIP, initialize $d^{(0)}=\delta_b$ and $c^{(0)}=0$, and propagate
\begin{equation}
d^{(k+1)}=d^{(k)}Q,\quad
c^{(k+1)}=c^{(k)}+d^{(k)}R.
\label{eq:influence-signed-propagation}
\end{equation}
Here $c^{(k)}$ accumulates the influence correction. Opposite contributions
arriving at the same state cancel exactly since they share identical
subsequent transitions. Substochasticity of $Q$ further ensures
$\|d^{(k+1)}\|_1\leq\|d^{(k)}\|_1$. 

\paragraph{Reusing query history.} Over successive queries, previously evaluated states can themselves serve as absorbing states for subsequent propagation. With the cached influence vector at $x$, $\widehat p(x)$, upon reaching $x$, an incoming signed mass $w$ contributes $w\widehat p(x)$ directly to the component accumulators, ceasing its propagation. This follows from the Markov property and allows the accumulated query history to intercept propagation along previously traversed regions.

\subsection{Influence Intervals for Early Stopping}
\label{sec:early-stop}

Since the LoD selection is discrete, we track deterministic influence intervals rather than requiring a fixed propagation tolerance, allowing DIP to stop with unresolved mass. Let $[\underline p_i,\overline p_i]$ be the current interval for $\widehat p_i(q)$. For single-point propagation, the remaining mass $r^{(k)}=\|m^{(k)}\|_1$ gives $a_i^{(k)}\leq\widehat p_i(q)\leq\min\{1,a_i^{(k)}+r^{(k)}\}$. Propagation stops when this unresolved mass can no longer change the selected level. For a signed update from $q_{\mathrm{old}}$ to $q_{\mathrm{new}}$, let $r_\pm^{(k)}$ and $c_i^{(k)}$ be the remaining positive/negative masses and the resolved influence change. The update starts from the cached interval $[\ell_i^{\mathrm{old}},u_i^{\mathrm{old}}]$ and carries it forward as $\widehat p_i(q_{\mathrm{new}})\in[\ell_i^{\mathrm{old}}+c_i^{(k)}-r_-^{(k)},\,u_i^{\mathrm{old}}+c_i^{(k)}+r_+^{(k)}]\cap[0,1]$. Thus, each moving query inherits the previous interval and widens it only by the unresolved signed correction. If the auxiliary discretization has a separate error bound $|\widehat p_i(q)-p_i(q)|\leq\zeta_i$, enlarge the current interval to $[\underline p_i,\overline p_i]=[\max\{0,\underline p_i-\zeta_i\},\min\{1,\overline p_i+\zeta_i\}]$.

For representation level $l$, the influence-weighted error lies in $\varepsilon_i^{(l)}(q)\in[\underline p_iV_i^{(l)},\,\overline p_iV_i^{(l)}]$. Given a representation-error budget $\varepsilon_{\mathrm{rep}}$, a level assignment $\mathbf l=(l_1,\ldots,l_K)$ is conservatively admissible when $\sum_i\overline p_iV_i^{(l_i)}\leq\varepsilon_{\mathrm{rep}}$. For the component-wise selection rule, we allocate this budget across components using allowances $\tau_i\geq0$ satisfying $\sum_i\tau_i\leq\varepsilon_{\mathrm{rep}}$, and select the coarsest level satisfying $\overline p_iV_i^{(l)}\leq\tau_i$. We stop early when every component’s selected level is unchanged for all influence values in its current interval; otherwise, propagation continues.

For signed propagation, we assign positive and negative residual allowances $B_j^\pm$ at query update $j$. Each allowance is limited by the current selection margin: $B_j^+$ is the largest additional positive influence mass that cannot invalidate any currently admissible level, and $B_j^-$ is the negative counterpart. If small contributions are pruned, their discarded magnitudes $e^+$ and $e^-$ count against the corresponding allowances. A planned stop therefore requires $e^\pm+r_\pm^{(k)}\leq B_j^\pm,$ together with an admissible representation assignment.

Since successive queries inherit uncertainty from previous updates, exhausting the uncertainty budget at an early query would leave little room for pruning and early stopping in subsequent queries. We therefore distribute the total budget $B_{\mathrm{tot}}^\pm$ evenly over a window of $H$ updates, redistributing any unused allowance among the remaining queries. Letting $C_j^\pm$ denote the cumulative expenditure before update $j$, we have

\begin{equation}
B_j^\pm=\frac{B_{\mathrm{tot}}^\pm-C_j^\pm}{H-j},\qquad C_{j+1}^\pm=C_j^\pm+e_j^\pm+r_{\pm,j}^{\mathrm{stop}}.
\label{eq:lod-temporal-budget}
\end{equation}

\begin{remark}
\label{rmk:remark}
The above assumes that discarded mass may reach any component. But with a validated upper bound $\beta_i(x)$ of $p_i(x)$, such as the first-hit probability hitting $\mathcal{O}_i$'s circumscribed sphere in free space, it gives the tighter component-wise account $e_i^\pm=\sum_{x\in\mathcal D_\pm}|d(x)|\beta_i(x).$
\end{remark}

\subsection{Efficient Responses for Local Geometry Edits}
\label{sec:local-geom}
Local geometric edits require updating only the affected grid transitions and first-exit operators in DIP. The spectral basis, however, depends on the entire scene and can be expensive to recompute. Since local modifications often preserve much of the low-frequency eigenspace, a natural thought is to reuse the previous eigenvectors to warm-start a block eigensolver such as LOBPCG.

Changes to transition weights alone allow direct reuse of the previous basis as an initial guess. When geometry changes, we discard entries corresponding to removed states and complete newly introduced states through \emph{harmonic extension}. Following the symmetrization in Section~\ref{sec:auxiliary-spectral}, let $L=I-\mathsf S$ be the updated symmetric graph Laplacian, partitioned into retained states $O$ and newly introduced states $N$. Given a previous eigenvector $u_O$ restricted to $O$, minimizing the discrete Dirichlet energy $\frac12 u^\top Lu$ over $u=(u_O,z)$ yields the harmonic extension $L_{NN}z_0=-L_{NO}u_O$.

For a mode with Laplacian eigenvalue $\lambda$, enforcing the eigenvalue equation on $N$ instead gives $(L_{NN}-\lambda I)z_\lambda=-L_{NO}u_O$. While this requires a different linear system for each mode, harmonic extension allows all modes to share a single factorization of $L_{NN}$. Subtracting the two equations gives $z_\lambda-z_0=\lambda(L_{NN}-\lambda I)^{-1}z_0$, and hence
\begin{equation}
\|z_\lambda-z_0\|_2
\leq
\frac{\lambda}{\lambda_{\min}(L_{NN})-\lambda}
\|z_0\|_2,
\qquad
0\leq\lambda<\lambda_{\min}(L_{NN}).
\label{eq:harmonic-extension-bound}
\end{equation}
Harmonic extension is thus  quite effective for the slowly decaying modes targeted by our spectral acceleration, provided that $\lambda\ll\lambda_{\min}(L_{NN})$, as is often the case for small, well-connected additions.

\section{Evaluation}
\label{sec:experiments}

\subsection{Influence-Guided Representation Selection}
\label{sec:experiments-e1}

% \subsubsection{Experimental Setup}
% \label{sec:e1-setup}

\begin{figure*}[ht]
  \centering
  \includegraphics[width=\textwidth]{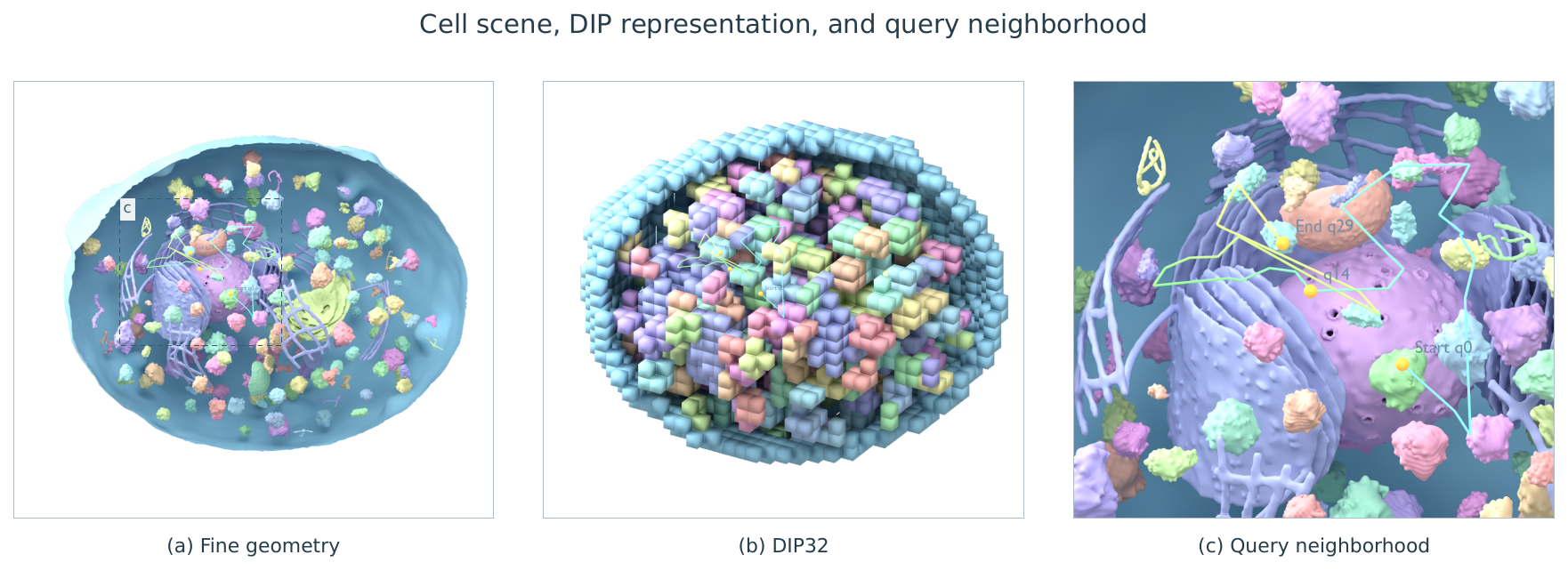}
  \caption{Cellular scene and auxiliary representation. The original fine geometry (a) and DIP32 surface dual cells (b) share a camera and consistent instance colors.
  The close-up (c) shows the query neighborhood marked by the dashed rectangle in (a).
  Only the outer cell membrane is cut for visibility;
  the nuclear envelope and other instances retain their original geometry. }
  \Description{Three views of the cellular scene: fine geometry, DIP32 surface cells, and a magnified neighborhood of the 30-query trajectory.}
  \label{fig:e1-scene}
\end{figure*}

\begin{figure}[ht]
  \centering
  \includegraphics[width=\linewidth]{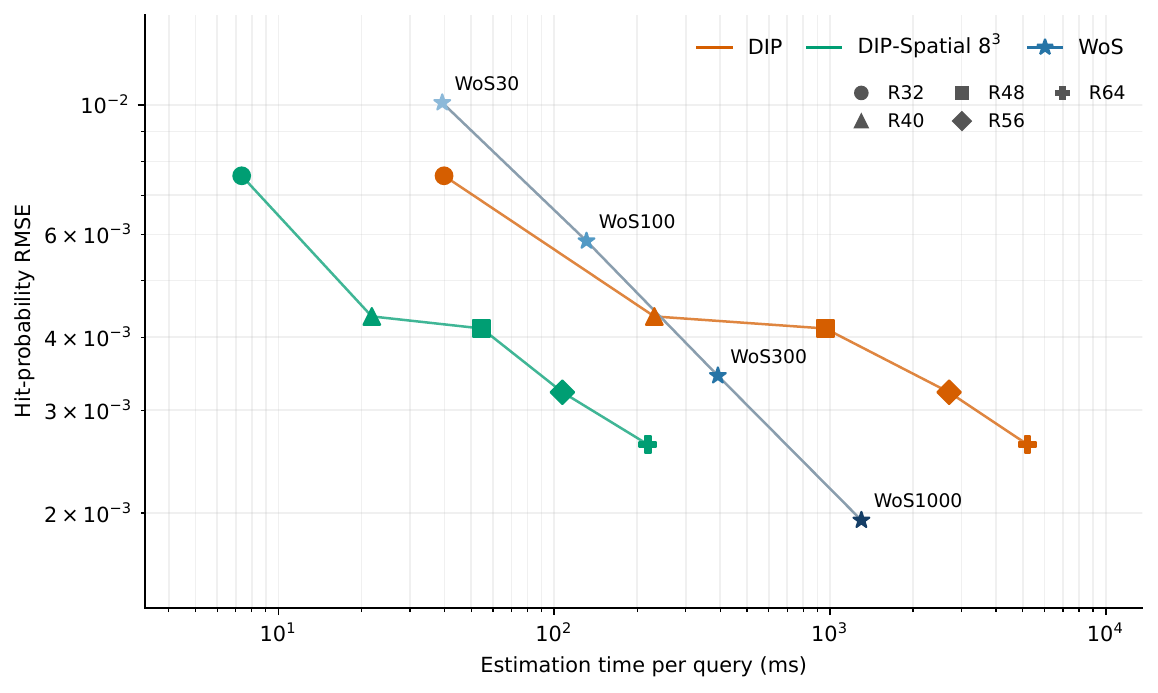}
  \caption{Hit-probability accuracy versus estimation time on the original queries.
  % Ordinary DIP and DIP-Spatial with maximum block extent $8^3$ use resolutions 32, 40, 48, 56 and 64.
  DIP-Spatial $8^3$ uses FP16 storage and FP64 multiply--accumulate.}
  \Description{Logarithmic accuracy--cost curves for ordinary DIP and DIP-Spatial across five resolutions and four original WoS estimation budgets.}
  \label{fig:e1-probability}
\end{figure}

% We use a cellular Laplace--Dirichlet problem with 214 instances, three geometric LoDs per instance, and 30 fixed queries.
% Figures~\ref{fig:e1-scene} and~\ref{fig:e1-object-lods} show the scene and representative hierarchies.
% The auxiliary grid estimates influence; WoS evaluates the final scalar solution on the selected geometry.

\begin{figure}[ht]
  \centering
  \includegraphics[width=1.0\linewidth]{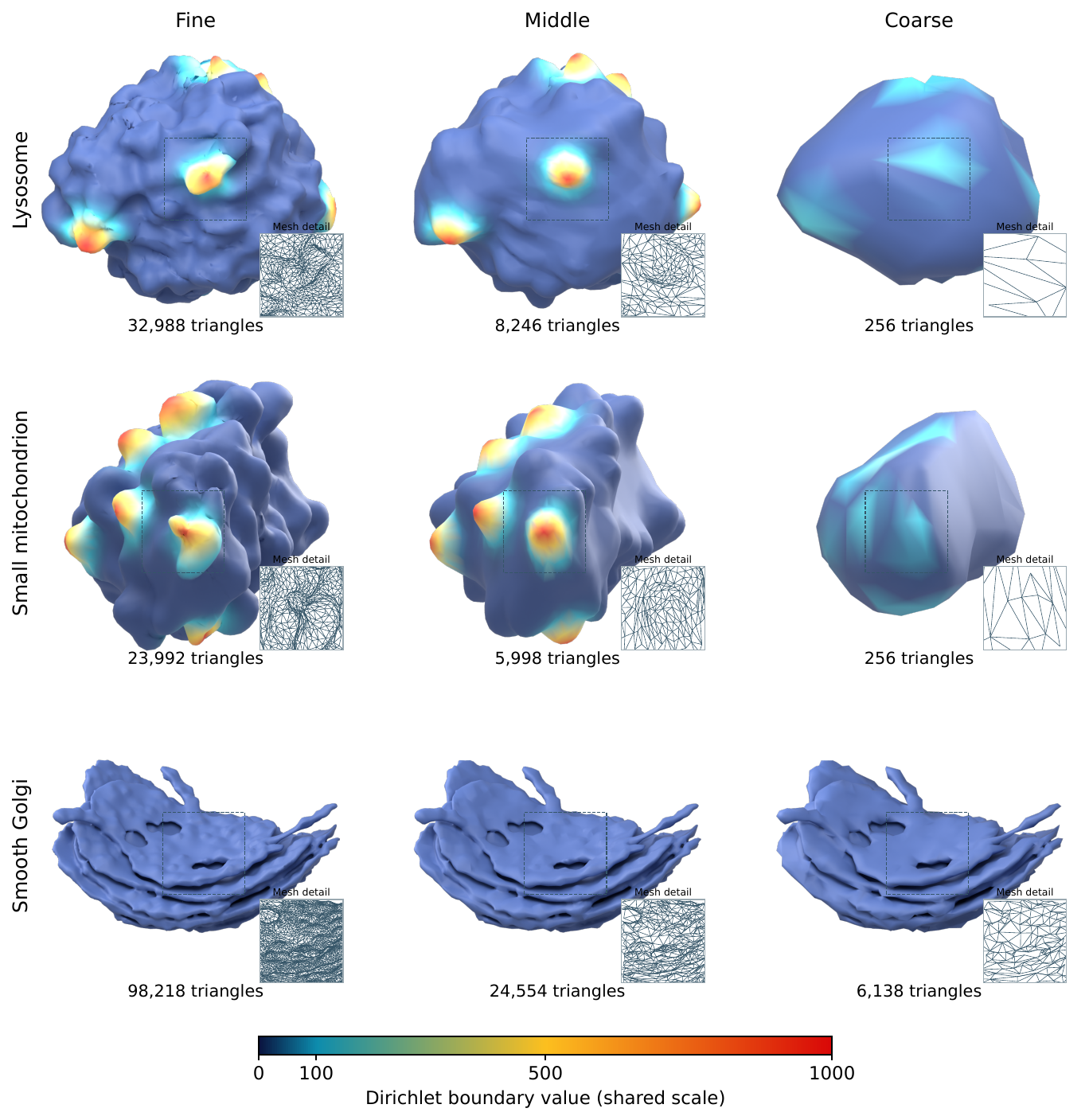}
  \caption{Representative object-level LoD  with Dirichlet boundaries.
  % Columns show fine, intermediate, and coarse representations of a lysosome, a small mitochondrion, and a Golgi model.
  % Each row shares a camera, scale, lighting, and Dirichlet-value color map.
  % Dashed boxes identify the projected regions shown in the mesh insets.
  }
  \Description{Three rows of representative objects at three levels of detail, with local triangulation views, triangle counts, and a shared boundary-value color scale.}
  \label{fig:e1-object-lods}
\end{figure}

Our first example is a cellular scene with 214 instances, each represented at three LoD (Figures~\ref{fig:e1-scene} and~\ref{fig:e1-object-lods}). We solve the Laplace equation with heterogeneous Dirichlet data at 30 fixed queries using 3,000 walks per query. Of particular interest are how errors in influence estimation propagate through LoD selection to the final solution, and how much of the computational savings from geometric simplification is retained after accounting for the cost of selection. For brevity, DIP32 and WoS100 indicate influence estimator given by DIP stemming from a $32^3$ uniform background grid and 100 WoS walks, respectively. Proper LoDs make sense in this scene as Figure~\ref{fig:e1-cost}: LoD by DIP32 achieves a close RMSE to full-fine much faster, while a full-coarse evaluation is severely affected by systematical bias.

% Selection uses ordinary DIP32 or the four WoS sampling budgets, with a shared response table, risk budgets and triangle-saving selector.
% Full-fine, full-coarse and distance-only selections provide controls; final scalar estimates use the common sampling budget and independent fine-geometry references.
% For the allocation and scalar comparisons, single-threaded online costs include estimation, selection, switching and scalar solving, excluding preparation, and use the median of three timing runs.

\subsubsection{Error Propagation}
\begin{figure}[ht]
  \centering
  \includegraphics[width=\linewidth]{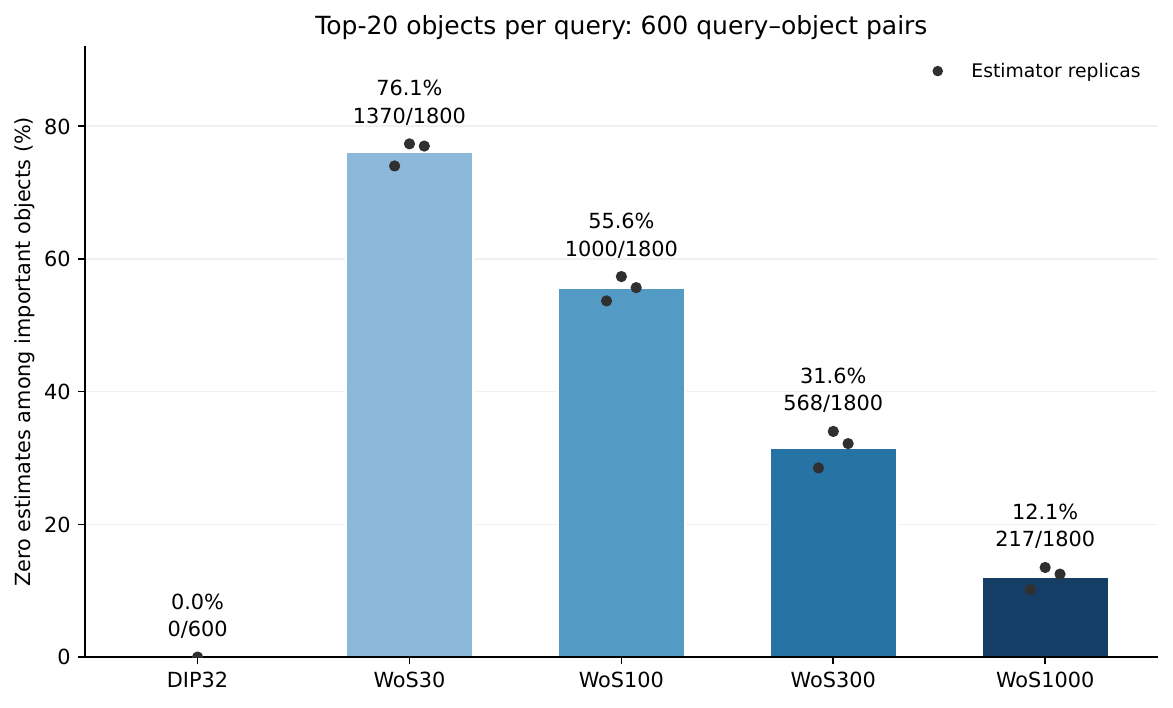}
  \caption{
  Zero-estimate rates for each query's top 20 objects by $p_i^{\mathrm{ref}}\max_l V_i^{(l)}$.
  % Zero estimates among reference-defined important components.
  % At each query, we select the 20 components with the largest reference hit probability times maximum response error, giving 600 shared query--component pairs.
  % Annotations give zero-estimate counts divided by total evaluations: 600 for deterministic DIP32 and 1,800 over three WoS estimator replicas.
  % Dots show individual 3-replica rates.
  }
  \Description{Zero-estimate rates for DIP32 and four WoS sampling budgets on a shared top-20-per-query component set, with raw counts and replica dots.}
  \label{fig:e1-important-zeros}
\end{figure}

Figure~\ref{fig:e1-probability} shows that DIP generally solves first-hit probability faster than WoS estimators reaching different error levels within a certain range, reflecting the efficiency of DIP. Furthermore, similar average RMSE of $\hat p_i(q)$ across influence estimators does not indicate closed effects on LoD selection. Though 
DIP32 and WoS30 incur comparable costs for influence estimation, their errors propagate quite differently through LoD selection. With $N$ independent walks, a component goes undetected with probability $(1-p_i)^N$, which is more severe for WoS estimators with less samples; while DIP distributes mass simultaneously along all available transitions, resolving even small hitting probabilities without requiring individual sampled hits. Due to its deterministic nature, DIP does not overlook rare events that all walks miss a small, distant but substantial object to the solution. As verified in Figure~\ref{fig:e1-important-zeros}, among the 20 components with the largest error index  $p_i^{\mathrm{ref}}\max_l V_i^{(l)}$ per query, WoS30 and WoS100 miss $76.1\%$ and $55.6\%$, respectively, whereas DIP32 does not. Whence compared with selections based on the reference $p_i^{\mathrm{ref}}(q)$, DIP32 selects a coarser level less often than WoS30 or WoS100 even when  WoS100 is more accurate on RMSE, which further brings about a much higher RMSE with similar speed-up in Figure~\ref{fig:e1-cost}. 

% To assess which components lose detail, we also run the same selector at the same budget using the reference hit probabilities $p_i^{\mathrm{ref}}(q)$. Among components for which this reference selection retains a fine or intermediate LoD, DIP32 selects a coarser level less often than WoS30 or WoS100 at all four budgets (Figure~\ref{fig:e1-allocation}(b)).

\begin{figure}[ht]
  \centering
  \includegraphics[width=1.0\linewidth]{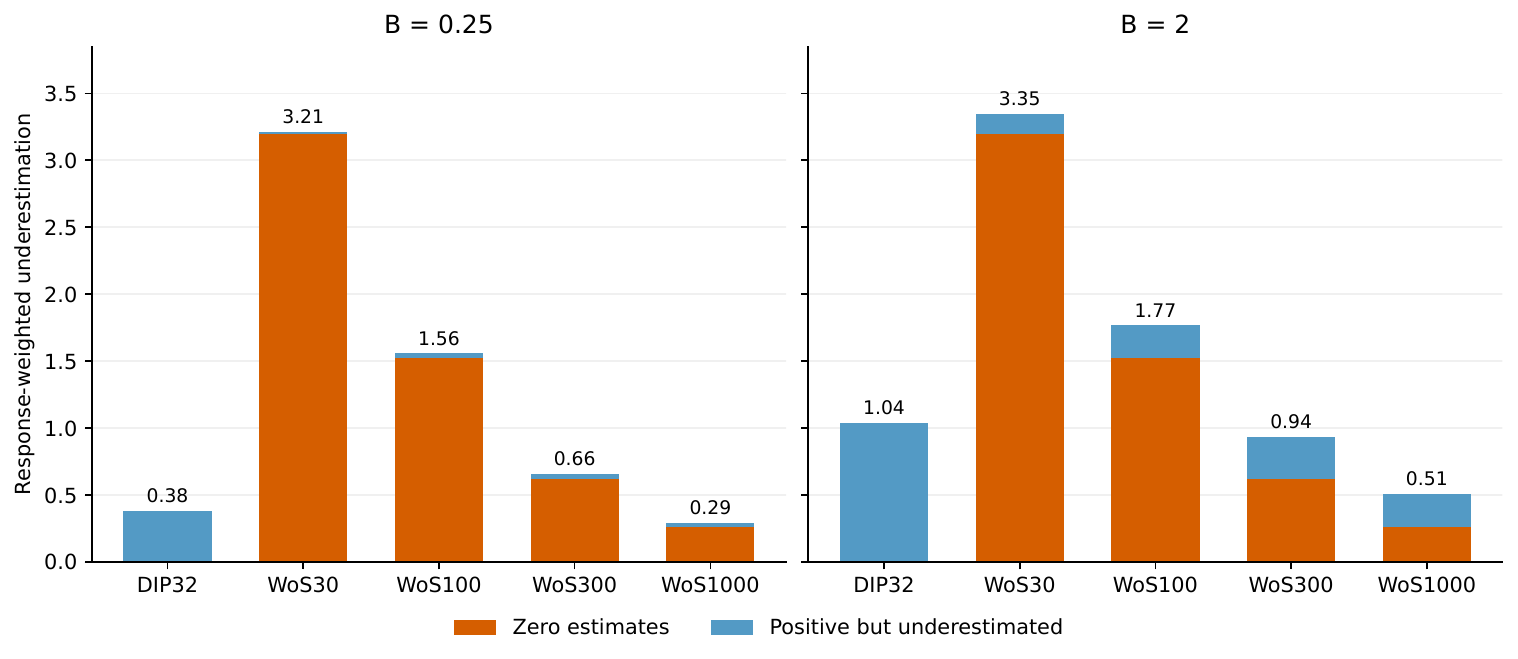}
  \caption{Sources of response-weighted underestimation on each method's actual selected plan, at $B=0.25$ and $B=2$.
  Orange sums $p_i^{\mathrm{ref}}V_i^{(l_i)}$ over components with estimated probability $\widehat p_i=0$: their influence-weighted risk is entirely omitted.
  Blue sums $(p_i^{\mathrm{ref}}-\widehat p_i)V_i^{(l_i)}$ where $0<\widehat p_i<p_i^{\mathrm{ref}}$: their risk is only partly counted.
  }
  \Description{Two stacked-bar panels split risk underestimation into orange exact-zero and blue positive-but-low probability contributions; nonzero DIP32 underestimation remains visible.}
  \label{fig:e1-risk-underestimation}
\end{figure}

Underestimating $p_i$ favors coarser representations, further amplifying the discrepancy $(p_i^{\mathrm{ref}}-\widehat p_i)V_i^{(l_i)}$ through a larger $V_i^{(l_i)}$. In particular, a missed component can be mistakenly simplified at no estimated error regardless of the prescribed budget. In contrast, an underestimated but positive influence allows DIP to recover finer representations as the budget $B$ tightens. Reducing $B$ from 2 to 0.25 decreases the response-weighted underestimate from 1.04 to 0.38 for DIP32, but only from 3.35 to 3.21 for WoS30 (Figure~\ref{fig:e1-risk-underestimation}). Accordingly, the scalar RMSE of DIP32 is nearly halved, while that of WoS30 remains almost unchanged (Figure~\ref{fig:e1-tradeoff}).

A relatively coarse auxiliary grid therefore suffices for effective LoD selection in this example. Although WoS300 yields more accurate hitting probabilities and agrees more closely with reference selection at $B=0.5$ (Figures~\ref{fig:e1-probability} and~\ref{fig:e1-allocation}), its scalar RMSE is nearly identical to that of DIP32, despite spending considerably more time estimating influence.

\subsubsection{A Favorable Trade-off between Computational Savings and Bias}
\begin{figure}[ht]
  \centering
  \includegraphics[width=1.0\linewidth]{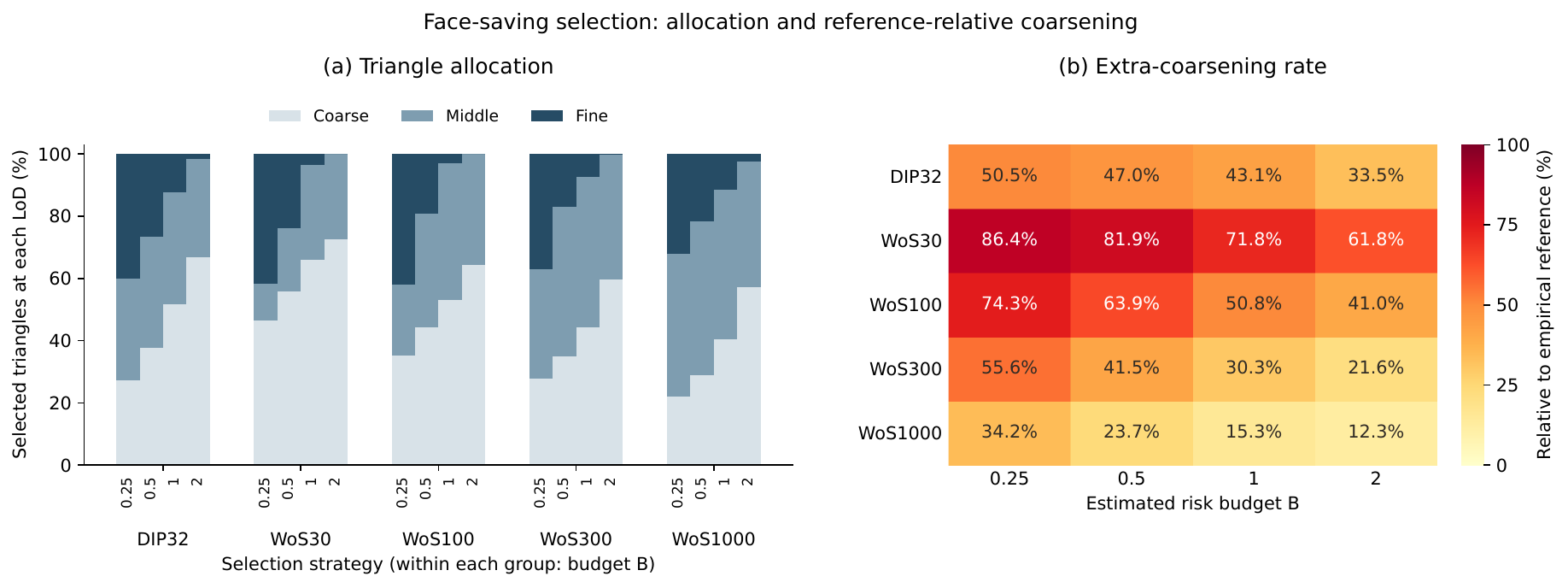}
  \caption{
  % Face-saving allocation and reference-relative coarsening.
  % (a) Shares of selected triangles at each LoD and four different budgets,pooled over queries and estimator replicates.
  % (b) Percentage of query-instance-replicate pairs selected coarser than an empirical reference,  among pairs for which that reference retains an intermediate or fine LoD.
  LoD allocation at four budgets. (a) Share of selected triangles at each LoD. (b) Percentage of selections coarser than the one based on reference probability among cases with fine or intermediate reference LoD.
  }
  \Description{Left: grouped stacked triangle-share bars. Right: a five-method by four-budget heatmap of empirical-reference-relative extra coarsening.}
  \label{fig:e1-allocation}
\end{figure}

All scalar solves use 3,000 walks per query. Increasing the budget $B$ allows the selector to remove more triangles by coarsening components whose estimated influence-weighted response error is small. Figure~\ref{fig:e1-allocation}(a) shows how the selected triangles are distributed across the three LoDs at each budget. 

\begin{figure}[ht]
  \centering
  \includegraphics[width=\columnwidth]{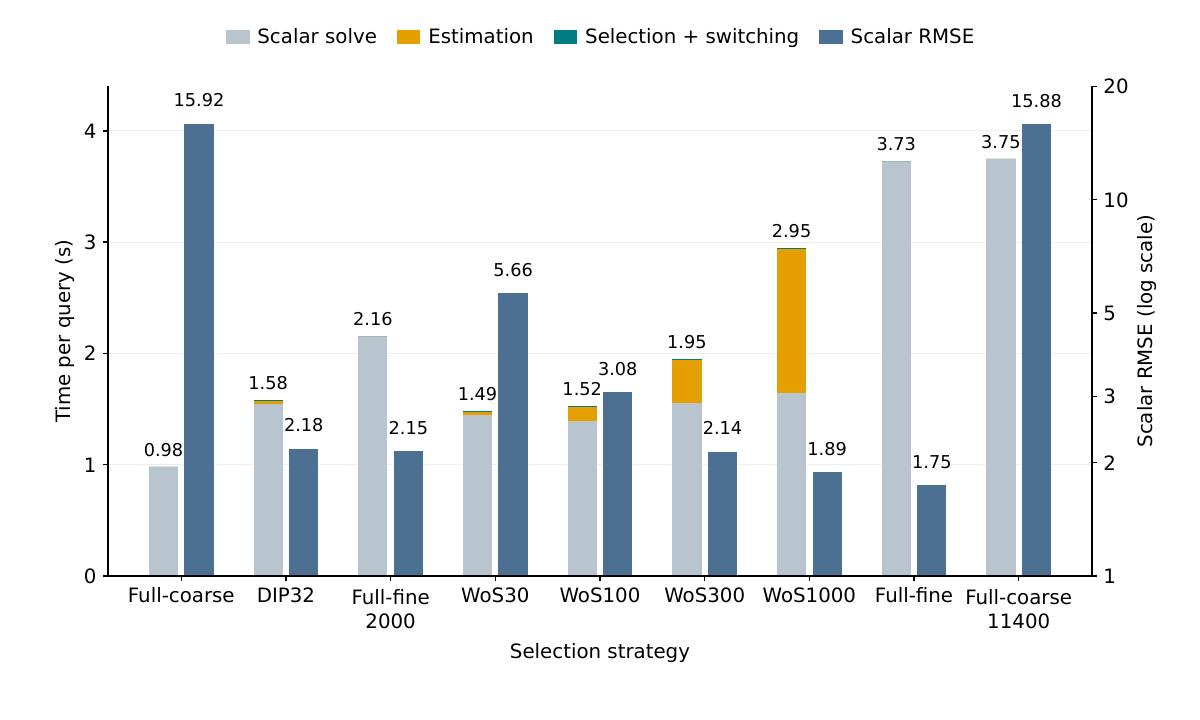}
  \caption{Composed online costs at $B=0.5$ using face-saving selection.
  All cases use 3000 WoS samples to solve for the scalar solution, except those specially marked for equal-time precision comparison.
  % Stacked costs include estimation, selection and switching, and scalar solving.
  % The full-fine control has RMSE 1.75 and reference speedup $1.00\times$; the full-coarse control, not plotted, has RMSE 15.92 and speedup $3.79\times$.
  }
  \Description{Stacked query-time bars for DIP32, four WoS estimators, and the full-fine control, annotated with RMSE and archived-control time ratios.}
  \label{fig:e1-cost}
\end{figure}

\begin{figure}[ht]
  \centering
  \includegraphics[width=0.9\linewidth]{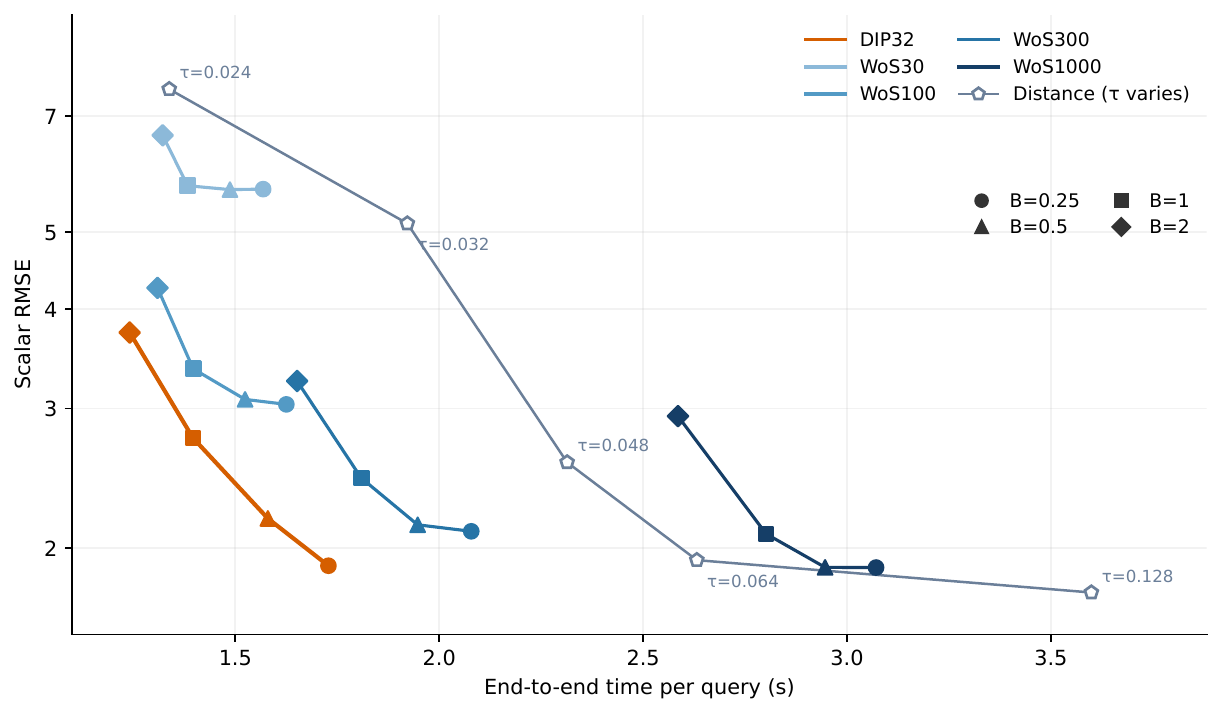}
  \caption{
  Scalar RMSE versus online time. Distance-only LoD thresholds are $\tau$ and $2\tau$ in normalized distance.
  % Scalar accuracy versus composed online cost.
  % For distance-only selection, $\tau$ thresholds the query-to-component fine-surface distance normalized by the outer cell membrane's bounding-box diagonal.
  % Normalized distances up to $\tau$, between $\tau$ and $2\tau$, and above $2\tau$ select fine, intermediate and coarse LoDs, respectively.
  % Orange denotes CA32; blue shades distinguish WoS30, WoS100, WoS300 and WoS1000.
  % Circles, triangles, squares and diamonds denote $B=0.25,0.5,1,2$ consistently across these curves.
  % Blue-gray open pentagons show distance-only selection at normalized thresholds $\tau=0.024,0.032,0.048,0.064,0.128$.
  % The measured $\tau=0.008,0.016$ points are omitted because their RMSE is at least half the full-coarse RMSE.
  % Each final scalar estimate uses 3,000 WoS paths per query and seed; timings use three repeats and accuracy uses three scalar seeds.
  % Original CA/WoS costs are retained; distance points combine archived and supplemental measurements.
  % Lines connect discrete tested configurations.
  }
  \Description{Accuracy--cost curves use orange DIP32 and blue WoS shades, with shared budget markers. A blue-gray distance curve uses open pentagons and threshold labels; the two highest-error distance points are omitted.}
  \label{fig:e1-tradeoff}
\end{figure}

Figure~\ref{fig:e1-tradeoff} shows how these allocations affect scalar accuracy and total online time, giving a favorable trade-off. As $B$ increases, DIP32 reduces query time at the cost of higher scalar RMSE. Taking each of its four measured RMSE values as an error threshold, DIP32 has the lowest online cost among the baselines that meet that threshold. Distance-only selection widely applied in LoD for rendering also costs more, further indicating the uniqueness of random walks. Figure~\ref{fig:e1-cost} shows where DIP32 gains time, which retains enough detail to match the scalar accuracy of WoS300, while its lower estimation cost preserves more of the time saved by simplifying the geometry.

% Probability RMSE is auxiliary influence error, not final scalar-solution RMSE.
\subsection{Accelerating Auxiliary Propagation}
\label{sec:e2}

DIP32 already provides sufficiently accurate influence estimates for LoD selection in this scene. We therefore ask how much of its propagation cost can be avoided while retaining the hitting probabilities of the chosen grid. There are three parallel opportunities as aforementioned: spatial and spectral precomputation, along with incremental updates.

\begin{figure}[h]
  \centering
  \includegraphics[width=1.0\linewidth]{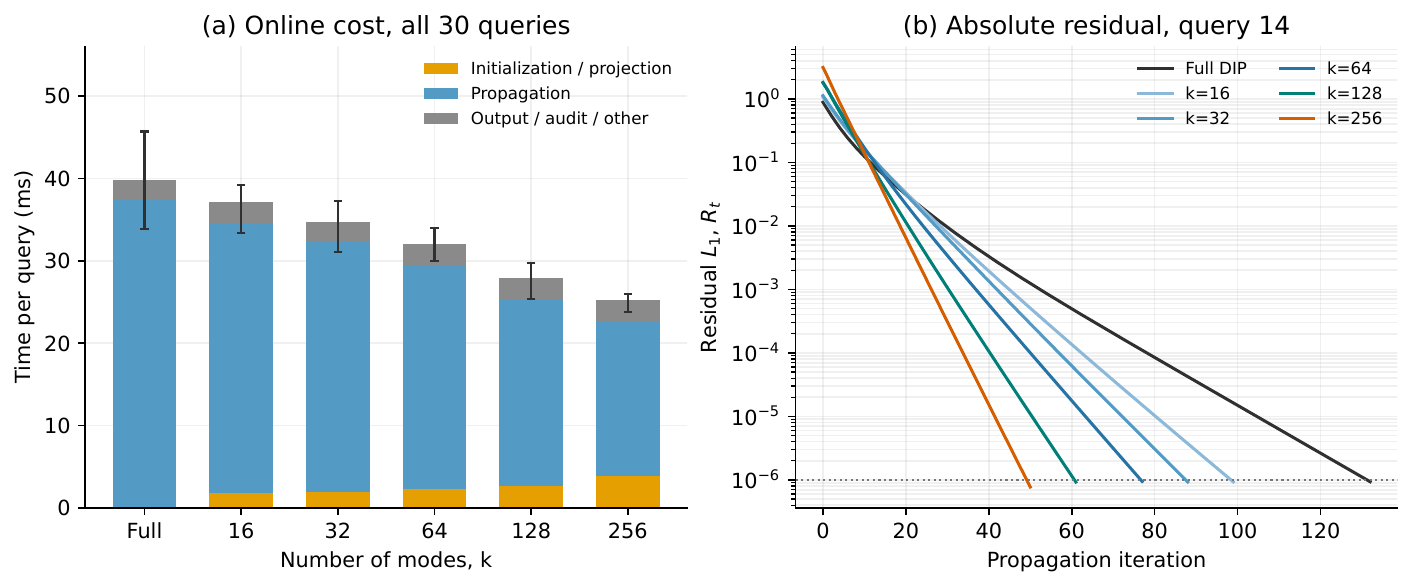}
  \caption{DIP32 spectral correction. (a) Online time breakdown. (b) Residual $L_1$ norm at query 14.}
  % \caption{DIP32 spectral correction on the original experiment setup \ref{sec:e1-setup} queries.
  % (a) Mean online time split into initialization/projection, propagation, and output/audit/other, with the range of three timing-round means.
  % (b) Absolute pending-residual $L_1$ norm $R_t$ at the preselected query 14.}
  \Description{Two panels: stacked online costs for full DIP and five mode counts, and absolute residual curves showing that larger mode sets shorten propagation despite potentially larger starting residuals.}
  \label{fig:e2-spectral}
\end{figure}

DIP-Spectral (Figure~\ref{fig:e2-spectral}) evaluates the contribution of slowly decaying modes in advance, so the remaining residual decays faster near convergence, whose offline overheads can be amortized by more queries. Including more modes shortens this tail, but the online additional projection cost absorbs part of the time saved. 

\begin{figure}[h]
  \centering
  \includegraphics[width=1.0\linewidth]{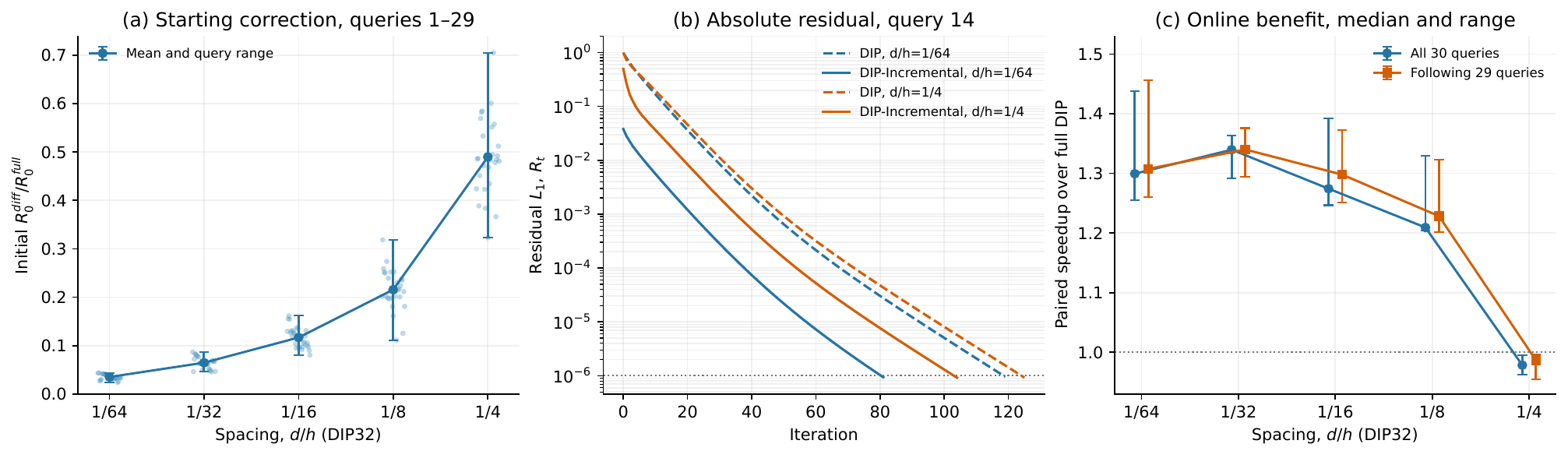}
  % \caption{DIP32 residual-preserving difference propagation on five fixed paths.
  % (a) Initial correction $L_1$ relative to the corresponding full solve for the 29 updates after initialization; dots are individual queries, and the line and whiskers show their mean and range.
  % (b) Absolute residual $L_1$ at query 14 for $d/h=1/64$ and $1/4$, retaining the actual starting magnitudes.
  % (c) Paired median speedup and three-round range for the complete 30-query path and its following 29 queries.}
    \caption{Incremental DIP32 across query spacings, with $d$ denoting the distance between successive queries and $h$ the grid spacing: (a) initial correction $L_1$ relative to a full solve; (b) residual $L_1$ at query 14; (c) full-path and update-only speedups.}
  \Description{Three panels show a growing initial correction as spacing increases, absolute residual trajectories at two spacings, and moderate online gains that disappear at the largest tested spacing.}
  \label{fig:e2-difference}
\end{figure}

For nearby queries, DIP-Incremental (Figure~\ref{fig:e2-difference}) starts from a smaller residual because the two source distributions largely cancel before reaching absorbing boundaries. As query spacing increases, less of the source cancels and the advantage dies down until almost indiscernible. Across all spacings, the update propagates both the source difference and the residual left by the previous query, so it recovers the same hitting probabilities as a fresh DIP32 solve up to the stopping tolerance.

\begin{figure}[t]
  \centering
  \includegraphics[width=1.0\linewidth]{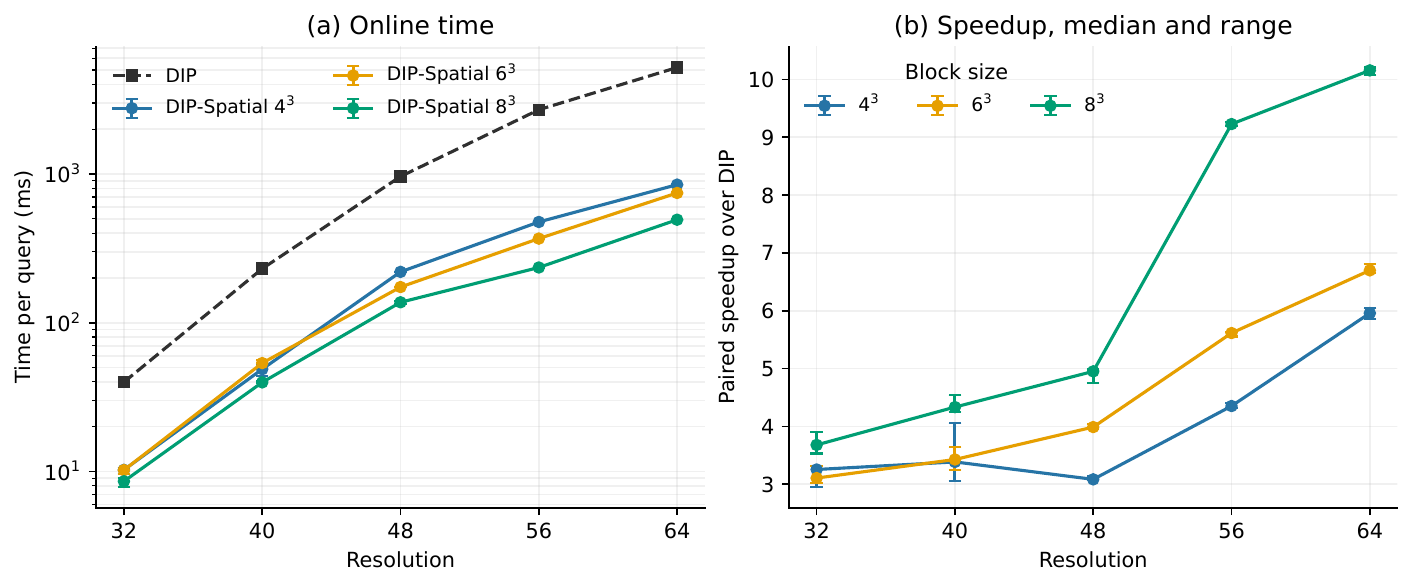}
  \caption{
  DIP-Spatial by resolution and block size: (a) mean query time; (b) median speedup over paired DIP.
  % DIP-Spatial across five grid resolutions and three maximum block sizes.
  % (a) Mean online time per query for ordinary DIP and DIP-Spatial; DIP-Spatial whiskers show the three-round range.
  % The DIP line uses the ordinary resolution sweep.
  % (b) Median paired DIP/DIP-Spatial speedup and its three-round range, using each configuration's paired DIP control.
  }
  \Description{Two panels compare ordinary DIP and three DIP-Spatial block sizes in online time, and show the original paired DIP-Spatial speedups across five resolutions.}
  \label{fig:e2-fasttree}
\end{figure}

On finer grids, propagation can visit many cells within a free region before any mass leaves it. DIP-Spatial replaces these repeated updates with a precomputed transfer from entry to first exit. The saving grows pronounced with merged blocks large enough, where influence estimation is up to roughly an order of magnitude faster than ordinary DIP (Figure~\ref{fig:e2-fasttree}). As a price, precomputing and storing the transfers incurs a cost that depends on block size $n$ (Table~\ref{tab:e2-fasttree-resources}), taking $O(n^2)$ for storage and online propagation. To remedy such issues, lower-precision storage reduces both the matrix footprint and online time on data loading with little change in accuracy. While aggressive truncation  sparsifies the block-boundary transition matrix but affects the estimated probabilities significantly (Table~\ref{tab:e2-transfer-storage}), which calls for rank-one matrix compensation for the truncated mass. Notably, only blocks large enough turns on sparsification due to heavier startup cost. Returning to Figure~\ref{fig:e1-probability}, ordinary DIP and DIP-Spatial reach nearly identical hitting-probability RMSE at each resolution. At a fixed resolution, the spatial transfers substantially reduce the time needed to recover that grid's influence estimates.

\begin{table}[t]
  \centering
  \scriptsize
  \setlength{\tabcolsep}{2pt}
  \caption{
  DIP-Spatial build time (excluding shared setup), retained storage, and whole-process peak memory by resolution.
  % DIP-Spatial construction and memory across five resolutions.
  % Retained storage estimates DIP-Spatial data structures; process peak is the measured peak working set of the complete benchmark process, including the shared scene/grid, paired DIP and buffers.
  % Construction excludes common scene/grid preparation and online queries.
  }
  \label{tab:e2-fasttree-resources}
  \resizebox{\linewidth}{!}{%
  \begin{tabular}{r rrr rrr rrr}
    \toprule
    & \multicolumn{3}{c}{Construction (s)} & \multicolumn{3}{c}{DIP-Spatial retained (MiB)} & \multicolumn{3}{c}{Process peak (MiB)} \\
    \cmidrule(lr){2-4}\cmidrule(lr){5-7}\cmidrule(lr){8-10}
    Resolution & $4^3$ & $6^3$ & $8^3$ & $4^3$ & $6^3$ & $8^3$ & $4^3$ & $6^3$ & $8^3$ \\
    \midrule
    32 & 0.121 & 0.241 & 0.495 & 36.1 & 78.5 & 110.3 & 418.8 & 441.0 & 475.6 \\
    40 & 0.446 & 0.922 & 1.372 & 158.9 & 262.7 & 285.6 & 532.2 & 608.8 & 636.3 \\
    48 & 0.513 & 0.849 & 2.729 & 170.2 & 253.3 & 507.2 & 567.5 & 623.3 & 836.9 \\
    56 & 0.989 & 2.816 & 5.221 & 345.6 & 800.1 & 866.4 & 739.4 & 1101.2 & 1161.5 \\
    64 & 0.824 & 1.803 & 4.097 & 235.9 & 493.2 & 655.1 & 699.6 & 886.4 & 1034.5 \\
    \bottomrule
  \end{tabular}}
\end{table}

\begin{table}[t]
  \centering
  \small
  \setlength{\tabcolsep}{3pt}
  \caption{Transfer-storage trade-offs
  % , using the same resolution-64 grid, maximum block side eight, and original Q30 queries.
  with the cumulative row-mass truncation budget$\tau$.}
  \label{tab:e2-transfer-storage}
  \begin{tabular}{lrrrrr}
    \toprule
    Representation & $\tau$ & \shortstack{Matrix\\(MiB)} & \shortstack{Time\\(ms)} & Speedup & \shortstack{RMSE\\($10^{-3}$)} \\
    \midrule
    \multicolumn{6}{l}{\emph{Precision}} \\
    Dense FP64 & -- & 143.24 & 351.10 & 1.00$\times$ & 2.6216 \\
    Dense FP32 & -- & 71.62 & 236.54 & 1.48$\times$ & 2.6216 \\
    Dense FP16 & -- & 35.81 & 176.27 & 1.99$\times$ & 2.6217 \\
    \midrule
    \multicolumn{6}{l}{\emph{Sparsification (FP64)}} \\
    Truncation & 0.1\% & 142.40 & 345.82 & 1.01$\times$ & 2.6117 \\
    Truncation + rank-one & 0.1\% & 142.47 & 342.20 & 1.02$\times$ & 2.6227 \\
    \addlinespace[2pt]
    Truncation & 2\% & 92.77 & 218.16 & 1.61$\times$ & 3.0954 \\
    Truncation + rank-one & 2\% & 95.02 & 252.71 & 1.38$\times$ & 2.6735 \\
    \addlinespace[2pt]
    Truncation & 5\% & 56.76 & 151.78 & 2.31$\times$ & 4.6242 \\
    Truncation + rank-one & 5\% & 58.00 & 217.82 & 1.61$\times$ & 2.4639 \\
    \bottomrule
  \end{tabular}
\end{table}

\begin{figure}[h]
  \centering
  \includegraphics[width=1.0\linewidth]{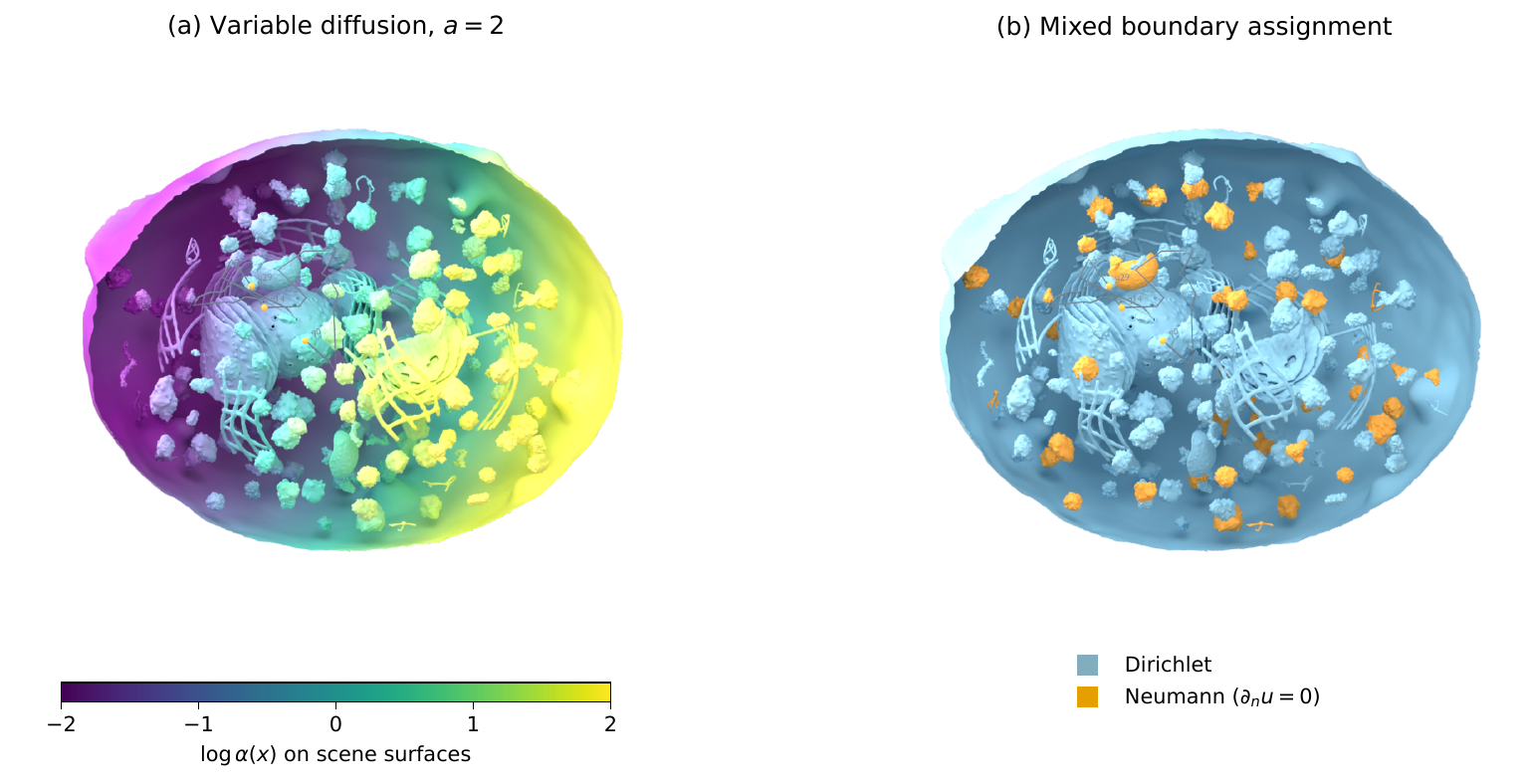}
  \caption{Physical configurations in the shared cellular scene.
  (a) The variable-diffusion field for $a=2$;
  %, shown as $\log\alpha$ on scene surfaces.
  (b) Mixed boundary assignment with 52 zero-Neumann instances and Dirichlet conditions on the remaining surfaces.
  %Geometry, camera and the display cut of the outer membrane follow E1; the original query trajectory is projected into the foreground for visibility.
  }
  \Description{Two views of the same cell scene: a spatially varying diffusion coefficient on the left, and blue Dirichlet surfaces with orange reflecting zero-Neumann instances on the right.}
  \label{fig:e3-setup}
\end{figure}

% alpha: 扩散系数；a: 系数场振幅；kappa: 屏蔽系数；L: 冻结场景长度；x_c: x方向场景中心。
% 表中mixed为真实零法向导数；影响度中固定rho=0.5的接触衰减不施加于标量求解。

\begin{comment}
\begin{table}[h]
  \centering
  \small
  \setlength{\tabcolsep}{3pt}
  \caption{Equation and boundary configurations.
  Variable diffusion uses $\alpha(x)=\exp[a\sin(2\pi(x-x_c)/L)]$, where $L$ is the fixed scene length and $x_c$ its center along the coefficient-varying axis.
  All surfaces are Dirichlet except the marked instances in the mixed case.}
  \label{tab:e3-configurations}
  \begin{tabular}{@{}lll@{}}
    \toprule
    Configuration & Equation & Parameters \\
    \midrule
    Laplace & $\Delta u=0$ & Baseline \\
    Variable & $\nabla\!\cdot(\alpha\nabla u)=0$ & $a\in\{1,2\}$ \\
    Screened & $\Delta u-\kappa^2u=0$ & $\kappa L\in\{1,4\}$ \\
    Mixed D/N & $\Delta u=0$ & $52$ instances: $\partial_nu=0$ \\
    \bottomrule
  \end{tabular}
\end{table}
\end{comment}

\begin{figure*}[t]
  \centering
  \includegraphics[width=0.9\textwidth]{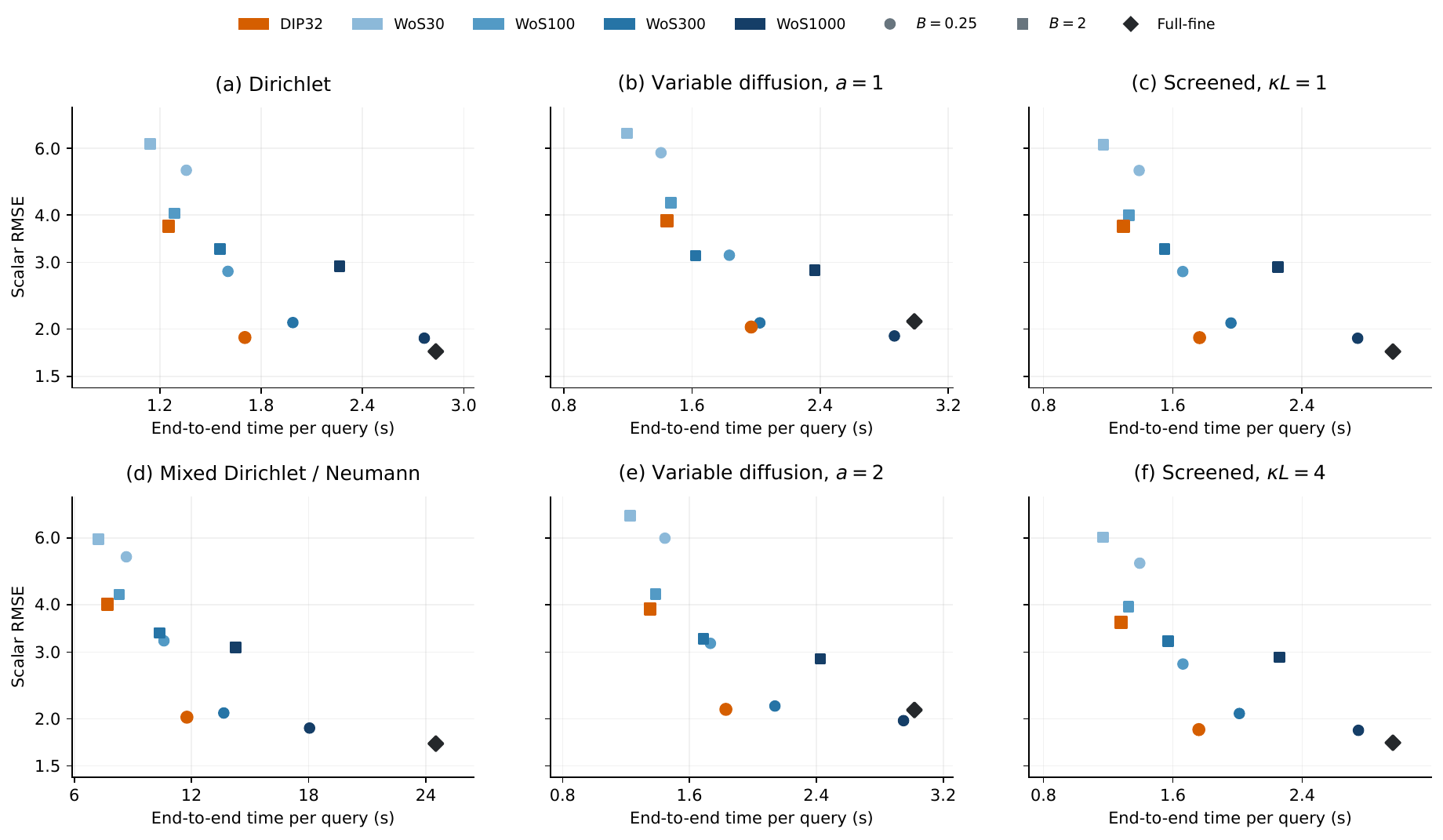}
  \caption{Final scalar RMSE versus end-to-end online time across six configurations:
  (a) Dirichlet, (b) variable diffusion with $a=1$, (c) screening with $\kappa L=1$,
  (d) mixed Dirichlet/Neumann, (e) variable diffusion with $a=2$, and (f) screening with $\kappa L=4$.
  The two screening settings correspond to $\kappa=1/L$ and $\kappa=4/L$, respectively.
  Here, \(L\) denotes the diagonal length of the axis-aligned bounding box of the reference cell membrane.
  }
  \Description{Six panels ordered as Dirichlet, variable diffusion a equals one, and screening kappa L equals one above mixed boundaries, variable diffusion a equals two, and screening kappa L equals four. Unconnected points use color to identify DIP32, WoS30, WoS100, WoS300 and WoS1000, and circles or squares to distinguish the two budgets. Black diamonds mark full-fine controls.}
  \label{fig:e3-scalar}
\end{figure*}

\begin{table}[t]
  \centering
  \small
  \setlength{\tabcolsep}{4pt}
  \caption{Online influence-estimation time and speed-up against DIP32 for Laplace with all-Dirichlet (D) and mixed Dirichlet/Neumann (D/N) BCs.
  % The last two columns divide each estimator's time by the DIP32 time under the same boundary configuration, showing DIP32's speedup at the tested sampling budgets rather than at matched estimation accuracy.
  }
  \label{tab:e3-mixed-influence}
  \begin{tabular}{@{}lrrrr@{}}
    \toprule
    Estimator & \shortstack{D time\\(ms)} & \shortstack{D/N time\\(ms)} & \multicolumn{2}{c@{}}{DIP32 speedup} \\
    \cmidrule(l){4-5}
    & & & D & D/N \\
    \midrule
    DIP32    & 39.86  & 68.43   & $1.00\times$  & $1.00\times$ \\
    WoS30   & 29.51  & 159.53  & $0.74\times$  & $2.33\times$ \\
    WoS100  & 98.51  & 525.16  & $2.47\times$  & $7.67\times$ \\
    WoS300  & 294.56 & 1589.64 & $7.39\times$  & $23.23\times$ \\
    WoS1000 & 984.19 & 5303.89 & $24.69\times$ & $77.51\times$ \\
    \bottomrule
  \end{tabular}
\end{table}

% Higher-sample influence estimation provides an additional accuracy benefit, particularly when simplification is more aggressive.
% At the conservative budget, DIP32's measured working points have lower mean scalar RMSE and lower online cost than WoS300, and approach the accuracy of WoS1000 at substantially lower cost.
% Some of these accuracy differences are small relative to the paired scalar-sampling variability and do not establish a consistent per-seed ordering.
% At the more permissive budget, WoS300 and WoS1000 yield lower scalar RMSE than DIP32 in every tested configuration, at a higher online cost.
% The larger accuracy gap is consistent with influence errors having greater consequences when more geometric detail is removed.
% DIP32 thus supplies competitive low-cost allocations across the tested equations and boundary conditions, while higher-sample WoS remains useful when tighter scalar accuracy justifies the additional influence-estimation expense.

\subsection{Generalization Across PDEs and Boundary Conditions}
\label{sec:experiments-e3}
\label{sec:e3}

Section~\ref{sec:experiments-e1} showed that influence-guided LoD selection reduces query time for the Dirichlet Laplace problem. We now vary the diffusion coefficient, introduce screening, or assign reflecting boundaries to a subset of the components (Figure~\ref{fig:e3-setup}). Keeping other settings fixed, for each configuration, we update the influence estimates $\hat p_i(q)$ and evaluate the selected geometry against a full-fine reference for the same equation and boundary conditions, aiming to verify whether such a useful accuracy--cost trade-off maintains.

Across both diffusion amplitudes and both screening strengths, DIP32 at the conservative budget approaches the scalar accuracy of the full-fine solve at lower online cost (Figure~\ref{fig:e3-scalar}(b,c,e,f)). As before, relaxing the budget permits further coarsening and reduces query time at the expense of scalar accuracy. Thus, the same response-error scales continue to guide LoD selection as diffusion changes where paths travel and screening attenuates their contribution.

The largest time savings occur with mixed Dirichlet--Neumann boundaries (Figure~\ref{fig:e3-scalar}(d)). Here, Walk on Stars (WoSt) paths continue after contact with a reflecting surface, incurring additional geometric queries. This makes simplification more valuable in the scalar solve and also amplifies the advantage of DIP when estimating $\hat p_i(q)$. Sampled influence estimates incur the cost of those geometric queries along each path, whereas DIP32 accounts for reflection through precomputed grid transitions. Moving from absorbing to mixed boundaries therefore raises sampled estimation time much more sharply than DIP32 time (Table~\ref{tab:e3-mixed-influence}). These extra geometric queries make further gains in scalar accuracy expensive: under aggressive simplification, WoSt can achieve a lower scalar RMSE than DIP32, but at a substantially higher total query time.

\subsection{Local Updates under Geometry Changes}
\label{sec:experiments-e4}

\begin{table*}[t]
  \centering
  \small
  \setlength{\tabcolsep}{3pt}
  \caption{Local reconstruction after incremental instance translations against full reconstruction with time unit ms. 
  Values in the “Time” columns are given as global reconstruction cost / local reconstruction cost.
  }
  \label{tab:e4-spectral-update}
  \label{tab:e4-ca-ft-update}
  \begin{tabular}{@{}rr rr rr rr r@{}}
    \toprule
    & & \multicolumn{2}{c}{DIP32} & \multicolumn{2}{c}{DIP-Spatial32} & \multicolumn{3}{c}{DIP-Spectral32} \\
    \cmidrule(lr){3-4}\cmidrule(lr){5-6}\cmidrule(lr){7-9}
    $\delta x/h$ & $(x-x_0)/h$
    & \multicolumn{1}{c}{Time} & \multicolumn{1}{c}{Ratio}
    & \multicolumn{1}{c}{Time} & \multicolumn{1}{c}{Ratio}
    & \multicolumn{1}{c}{Time} & \multicolumn{1}{c}{Ratio}
    & \multicolumn{1}{c}{Mean Steps} \\
    \midrule
    0.01  & 0.01
    & 1105.43 / 4.72 & $234.2\times$
    & 1567.85 / 15.06 & $104.1\times$
    & 1141.120 / 6.755 & $168.9\times$
    & 91.33 / 91.33 \\
    0.25  & 0.26
    & 1227.69 / 4.39 & $279.7\times$
    & 1646.52 / 25.88 & $63.6\times$
    & 2057.931 / 6.094 & $337.7\times$
    & 91.67 / 91.67 \\
    1     & 1.26
    & 1140.11 / 7.79 & $146.4\times$
    & 1786.96 / 21.54 & $82.9\times$
    & 1979.455 / 6.574 & $301.1\times$
    & 94.33 / 94.67 \\
    -1.26 & 0
    & 1180.28 / 4.72 & $249.8\times$
    & 1675.01 / 24.85 & $67.4\times$
    & 1186.394 / 5.803 & $204.4\times$
    & 91.33 / 91.33 \\
    \bottomrule
  \end{tabular}
\end{table*}

We incrementally translate a small mitochondrion along the $x$-axis and finally restore its original position, with displacements measured in units of the grid spacing $h$. Both DIP32 and DIP-Spatial32 substantially reduce reconstruction costs by updating only the affected grid neighborhoods and spatial blocks, respectively (Table~\ref{tab:e4-ca-ft-update}). Their estimated hitting probabilities coincide with those obtained by rebuilding the entire auxiliary representation.

Updating DIP-Spectral is more challenging since a local geometric perturbation can affect eigenmodes throughout the domain. Harmonic extension allows us to reuse the previous spectral basis at a fraction of the cost of recomputing it. 
% We measure the resulting subspace deviation by $d_{\mathrm{sub}}=
% {\|Q_{\mathrm{loc}}Q_{\mathrm{loc}}^\top-
% Q_{\mathrm{new}}Q_{\mathrm{new}}^\top\|_F}/{\sqrt{2k}}$
% where $Q_{\mathrm{loc}}$ and $Q_{\mathrm{new}}$ are orthonormal bases of the updated and reference eigenspaces, respectively. 
Our experiments show that the propagation results and speedups after local spectral correction are nearly identical to global reconstruction(Table~\ref{tab:e4-ca-ft-update}).
Despite the noticeable deviation after a one-cell translation, the resulting hitting probabilities remain accurate since the approximate basis merely determines the initial occupation, while subsequent residual propagation under the updated operator corrects the remaining discrepancy.

\section{Conclusion}
Just as visual importance guides geometric simplification in rendering, physical influence can guide scene simplification in PDE solving. Our results suggest that even approximate knowledge of influence can substantially reduce the geometric cost of random walks. In particular, the precision required of influence estimates is ultimately determined by the representation decisions they inform. Our work thus extends the on-demand philosophy of Monte Carlo PDE solvers from solution evaluation to scene representation.

\bibliographystyle{ACM-Reference-Format}
\bibliography{sample-base}


\appendix
\section{Proofs}

\begin{proof}[Proof of Proposition~\ref{thm:dipole-cancellation}]
Let $G_t$ denote the heat kernel with diffusivity $D$. By translation
and rotational invariance, take $q=0$ and $h=ae_1$, where $a=\|h\|$.
Then $d(t,x)=G_t(x-h)-G_t(x)$ changes sign across the perpendicular
bisector $x_1=a/2$. Integrating out the transverse coordinates gives
\begin{equation}
\begin{aligned}
\|d(t,\cdot)\|_{L^1}
&=2\int_{x_1>a/2}\bigl(G_t(x-h)-G_t(x)\bigr)\,dx\\
&=2\int_{-a/2}^{a/2}
\frac{e^{-s^2/(4Dt)}}{\sqrt{4\pi Dt}}\,ds\\
&=2\operatorname{erf}\!\left(\frac{a}{4\sqrt{Dt}}\right).
\end{aligned}
\end{equation}
The bound follows from
$\operatorname{erf}(z)\leq\min\{1,2z/\sqrt{\pi}\}$ for $z\geq0$.
\end{proof}

\end{document}